\documentclass[aps,prl,reprint,superscriptaddress,longbibliography,floatfix]{revtex4-2}
\usepackage[T1]{fontenc}
\usepackage[utf8]{inputenc}
\usepackage{amsmath,amssymb}
\usepackage{graphicx}
\graphicspath{{./}{Nove slike/}}
\usepackage[hidelinks]{hyperref}
\usepackage{xcolor}
\usepackage{xr}
\usepackage{dsfont}
\usepackage{comment}

\IfFileExists{SM_new1.aux}{%
  \externaldocument[SM-]{SM_new1}%
}{%
  \newlabel{SM-fig:deltaCDW}{{S4}{9}{}{}{}}%
  \newlabel{SM-eq:tabLocal}{{S2}{5}{}{}{}}%
  \newlabel{SM-sec:uniform}{{S2}{2}{}{}{}}%
  \newlabel{SM-tab:fluxsurvey}{{S3}{7}{}{}{}}%
  \newlabel{SM-tab:tab-charge}{{S4}{9}{}{}{}}%
}

\newcommand{\st}{\mathrm{st}}
\newcommand{\SC}{\mathrm{SC}}

\newcommand{\CDW}{\mathrm{CDW}}

\begin{document}

\title{Spin Connection Can Switch Interaction-Driven\\
Mass Generation on Hyperbolic Lattices}
\author{Ana \DJ{}or\dj{}evi\'{c}}
\affiliation{Faculty of Physics, University of Belgrade, Studentski Trg 12-16, 11000 Belgrade, Serbia}
\author{Vladimir Juri\v{c}i\'{c}}
\email{vladimir.juricic@usm.cl}
\affiliation{Departamento de F\'{i}sica, Universidad T\'{e}cnica Federico Santa Mar\'{i}a, Casilla 110, Valpara\'{i}so, Chile}

\begin{abstract}
On a half-filled bipartite lattice, the tendency of repulsive electrons to develop staggered order depends on the spectral weight near the Fermi energy. We show that the geometric phase a spinor acquires around a plaquette, encoded in the spin connection, can redistribute this weight and thereby determine whether repulsion generates a fermion mass. Within Hartree theory for the Hubbard model on hyperbolic lattices with open boundary conditions (OBC), the spin connection induces N\'eel order on a $\{10,3\}$ lattice and restores a time-reversal-symmetric state with no local spin polarization on a $\{12,3\}$ lattice at the same repulsion and interior coordination. Kasteleyn's dimer theorem identifies the plaquette flux at which all dimer coverings contribute with the same phase, maximizing the product of the absolute single-particle energies. For ordinary hopping, the zero-energy density of states vanishes on $\{10,3\}$ and is finite on $\{12,3\}$. The spin connection reverses this pattern, making the zero-energy density of states finite on $\{10,3\}$ and zero on $\{12,3\}$. Whether hopping with or without the spin connection realizes the Kasteleyn flux depends only on the Schl\"afli symbol $\{p,q\}$. Across the seven tilings studied where only one hopping prescription realizes this flux, shifting away from it promotes mass generation and shifting onto it suppresses mass generation. On both the $\{10,3\}$ and $\{12,3\}$ lattices, the instability toward a charge-density wave driven by nearest-neighbor repulsion switches in the same way.
\end{abstract}
\maketitle

\textit{Introduction.---}When interactions gap a metal or semimetal, they often do so by spontaneously generating a fermion mass. On a half-filled bipartite lattice, for instance, repulsive electrons develop N\'{e}el order~\cite{ref1}, which acts as such a mass~\cite{ref2,ref3,ref4}. In mean-field theory, this order sets in at a coupling inversely proportional to the bare susceptibility of the ordering channel. Because the mass mixes each eigenstate only with its partner at the opposite energy, this susceptibility is governed by the density of states (DOS) near the Fermi energy. On the honeycomb lattice, the DOS vanishes at the bulk Dirac points, so the semimetal survives up to a Gross--Neveu--Yukawa quantum critical point~\cite{ref5,ref6,ref7,ref8}. At a zigzag edge, by contrast, zero-energy states make the susceptibility diverge, and order nucleates well below the bulk critical coupling~\cite{ref9,ref10,ref11,ref12}. The onset of mass generation is thus set by how the lattice places spectral weight near zero energy, through its connectivity, its boundaries, and the hopping phases of the electrons.

Lattice geometry offers a further handle on these low-energy states. Regular $\{p,q\}$ tilings of the hyperbolic plane, with $q$ plaquettes of $p$ sides at each vertex, can share a coordination while differing in plaquette size. They have been realized in microwave resonators~\cite{ref23,ref24}, electrical circuits~\cite{ref25,ref26,ref27}, and photonic lattices~\cite{ref28}, with direct access to boundary propagation~\cite{ref29,ref30,ref31}, and their spectra host semimetallic crossings~\cite{ref13} and flat bands~\cite{ref14,ref15}. Because a finite fraction of sites stays at the boundary as an open hyperbolic lattice grows, boundary spectral weight can influence the onset of order~\cite{ref21,ref22}. With ordinary hopping on bipartite tilings, on-site and nearest-neighbor repulsion favor N\'eel and charge-density-wave (CDW) order, respectively~\cite{ref22,ref32}. Both orders develop at weak repulsion when strain flattens a band near zero energy on $\{10,3\}$~\cite{LeongRoyStrain2025}, while nonreciprocal hopping lowers their critical couplings~\cite{LeongRoy2026} and amplifies them in a magnetic field~\cite{LeongRoyAmplified2025}. Even at fixed hopping magnitudes, however, spinors tied to local tangent frames acquire a geometric phase from parallel transport along the bonds~\cite{ref33,ref34,ref35}. Analogous gauge fields act on the sublattice pseudospin of curved and disclinated graphene~\cite{ref36,ref37,ref38}, and in continuum Dirac theories negative curvature can favor dynamical mass generation~\cite{ref39,ref40,ref41}. On a lattice, the resulting spin connection imprints a phase on paths around each plaquette~\cite{ref42,ref43} that, unlike a magnetic flux~\cite{ref44,ref45,ref46}, is opposite for the two spin components and thus preserves time reversal. On a finite $\{10,3\}$ tiling, it raises the low-energy spectral weight~\cite{ref47}, which should favor mass generation. Does parallel transport then necessarily promote interaction-driven order, and if not, what property of the tiling decides the outcome?

\begin{figure}[t]
\centering
\includegraphics[width=\columnwidth]{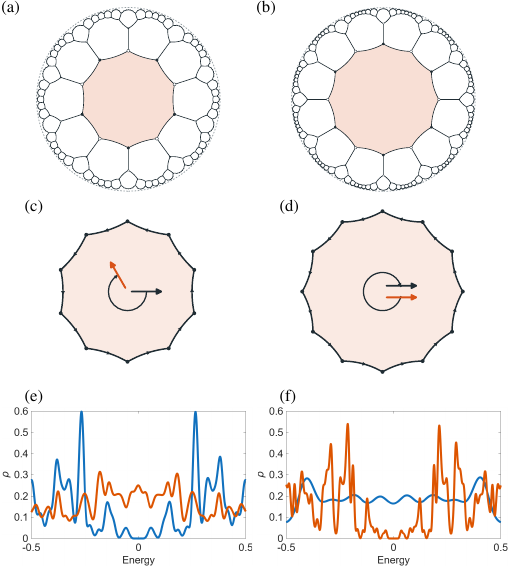}
\caption{Open (a) $\{10,3\}$ and (b) $\{12,3\}$ lattices in the Poincar\'{e} disk. Two generations from a central plaquette (shaded), with 490 and 972 sites, respectively, are displayed. Bonds are geodesics, filled (open) circles mark sublattice A (B), and both tilings have three neighbors per interior site. With the spin connection, each bond carries the link matrix $\mathcal{U}_{ij}$ of Eqs.~\eqref{eq:hopping} and~\eqref{eq:phase}. Panels (e),(f) use three generations, with 2880 and 7680 sites on the $\{10,3\}$ and $\{12,3\}$ lattices, respectively. (c),(d) Parallel transport around the shaded plaquettes of (a) and (b). The tangent frame (black arrow) returns rotated (orange arrow) by the angle defect of Eq.~\eqref{eq:holonomy}, $\Delta\theta_{10,3}=4\pi/3$ in (c) and $\Delta\theta_{12,3}=2\pi$ in (d). On $\{10,3\}$ the two spin components thus acquire $\Phi_\SC=\pm2\pi/3$, away from the Kasteleyn flux $\Phi_K=0$ of Eq.~\eqref{eq:kasteleyn}, which ordinary hopping realizes. On $\{12,3\}$ the full turn gives $W_p=-1$, so the spin connection realizes $\Phi_K=\pi$, whereas ordinary hopping, with $\Phi=0$, does not. (e),(f) Normal-state density of states per site and spin, $\rho$, versus energy $E/t$ for $|E|\le 0.5t$, for ordinary hopping (blue) and with the spin connection (orange), from the kernel-polynomial spectra in Figs.~S5(a,b) and S6(a,b) of the SM~\cite{ref55}. By moving the flux away from $\Phi_K$, the spin connection fills the dip at zero energy on $\{10,3\}$. By moving it onto $\Phi_K$, it depletes the weight near zero energy on $\{12,3\}$.}
\label{fig:geometry}
\end{figure}

\begin{figure}[t]
\centering
\includegraphics[width=\columnwidth]{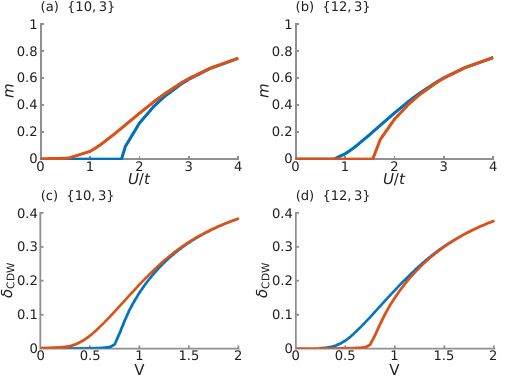}
\caption{Ordering at zero temperature on (a,c) the 2880-site $\{10,3\}$ and (b,d) the 7680-site $\{12,3\}$ lattice. Blue and orange denote ordinary and geometric hopping, respectively. (a,b) Uniform N\'eel order parameter $m$ versus $U/t$ from Eq.~\eqref{eq:gap}.  (c,d) Staggered charge imbalance for the two hoppings. The coupling and imbalance are in the plotting units of Fig.~S4, common to both hoppings within each panel. The spin connection favors order on $\{10,3\}$, where it makes the zero-energy density of states (DOS) finite, and suppresses order on $\{12,3\}$ by depleting the DOS at zero energy. The DOS is shown in Fig.~\ref{fig:geometry}(e,f) and the SM~\cite{ref55}, Sec.~S6.}
\label{fig:order}
\end{figure}

\begin{figure}[t]
\centering
\includegraphics[width=\columnwidth]{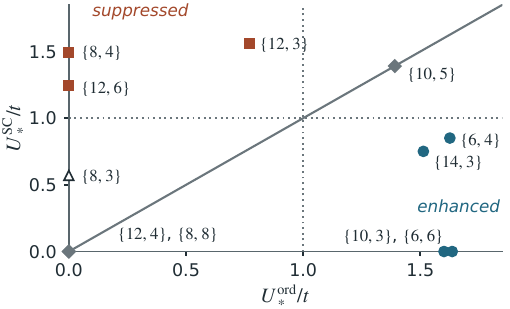}
\caption{Critical couplings $U_*/t$ for uniform N\'eel order with ordinary hopping (horizontal) and with the spin connection (vertical), obtained from Eq.~\eqref{eq:susceptibility}. Each point is one open tiling (Table~S3 in SM~\cite{ref55}). Above (below) the diagonal the spin connection raises (lowers) the critical coupling. Circles and squares mark tilings where only ordinary hopping ($p\equiv2\pmod{4}$) or only geometric hopping ($p/q$ an even integer) realizes the Kasteleyn flux $\Phi_K$ of Eq.~\eqref{eq:kasteleyn}, respectively. The triangle denotes neither, and diamonds denote gauge-equivalent hoppings ($W_p=+1$) on the diagonal. Points on an axis have zero-energy levels away from $\Phi_K$. All seven circles and squares have the larger $U_*$ at $\Phi_K$ and lie in the two switching regions bounded by the dotted $U=t$ lines. At this repulsion only ordinary hopping orders in the upper left and only geometric hopping in the lower right.}
\label{fig:tilings}
\end{figure}

Here we show within mean-field theory that the spin connection can switch interaction-driven mass generation on open hyperbolic lattices. The $\{10,3\}$ and $\{12,3\}$ lattices both have three neighbors per interior site [Fig.~\ref{fig:geometry}(a,b)]. Yet at half filling and the same Hubbard repulsion, spinor parallel transport induces N\'eel order on $\{10,3\}$ and restores the unpolarized state on $\{12,3\}$ [Fig.~\ref{fig:order}(a,b)]. The two lattices exchange the zero-energy behavior of the DOS 
when the spin connection is turned on, as shown in  Fig.~\ref{fig:geometry}(e,f) and  Supplemental Material (SM), Sec.~S6~\cite{ref55}. Parallel transport shifts the plaquette flux away from the Kasteleyn value on $\{10,3\}$ and onto it on $\{12,3\}$, as shown in [Fig.~\ref{fig:geometry}(c,d)], with the Kasteleyn value fixed by the dimer theorem~\cite{ref48,ref49,ref50} as the flux that maximizes the product of the absolute single-particle energies. The pattern extends to all seven tilings studied where only one hopping prescription realizes the Kasteleyn flux, see Sec.~S4 of the SM~\cite{ref55}. In each case, that prescription weakens the staggered spin response and raises the critical coupling for N\'eel order [Fig.~\ref{fig:tilings}]. Nearest-neighbor repulsion reveals the same reversal in the charge channel, with the spin connection favoring a CDW on $\{10,3\}$ and suppressing it on $\{12,3\}$ [Fig.~\ref{fig:order}(c,d)].

\textit{Interacting spinors on a hyperbolic lattice.---}We consider a finite open patch of a regular tiling $\{p,q\}$ of the Poincar\'{e} disk~[Fig.~\ref{fig:geometry}(a,b)].
Each plaquette has $p$ geodesic edges and $q$ plaquettes meet at an interior vertex, with $(p-2)(q-2)>4$ for negative curvature~\cite{ref51}.
We retain complete plaquettes and take $p$ even, so nearest neighbors belong to opposite sublattices.
The half-filled Hamiltonian is
\begin{equation}
H=H_0+U\sum_i\left(n_{i\uparrow}-\tfrac12\right)
\left(n_{i\downarrow}-\tfrac12\right),
\label{eq:Hubbard}
\end{equation}
where $U>0$ and the hopping term for a two-component fermion $c_{i}=\begin{pmatrix} c_{i\uparrow} & c_{i\downarrow} \end{pmatrix}^T$ is
\begin{equation}
\begin{split}
H_0&=-t\sum_{\langle i,j\rangle}\left(c_i^\dagger \mathcal{U}_{ij}c_j+\mathrm{h.c.}\right),\\
\mathcal{U}_{ij}&=\exp(i f^W_{ij}\frac{\sigma_z}{2}).
\end{split}
\label{eq:hopping}
\end{equation}
Each undirected bond appears once and has the same hopping magnitude $t$.
The link matrix $\mathcal{U}_{ij}$ expresses the spinor at $j$, transported along the bond, in the local frame at $i$~\cite{ref47,ref52}.
The half-angle reflects the spinor representation of a tangent-frame rotation.
In complex disk coordinates $z_i$ with $|z_i|<l$, where $l$ sets the disk radius, the rotation angle is~\cite{ref55}
\begin{equation}
f^W_{ij}=-i\log\left(\frac{l^2-z_i\bar z_j}{l^2-\bar z_i z_j}\right).
\label{eq:phase}
\end{equation}

Equation~\eqref{eq:hopping} applies to a doublet that follows the local tangent frame, or to two internal states engineered to acquire these opposite hopping phases.
A spin preserved in a common laboratory frame instead has $\mathcal{U}_{ij}=1$. 

To see how the distinction enters an electron's kinetic energy, consider two paths along the perimeter of a plaquette that connect the same pair of sites.
Following the first path and returning along the second gives a closed loop.
The ordered product of link matrices around it defines the plaquette holonomy $W_p$.
Local frame rotations cancel at intermediate sites, so the eigenvalues of $W_p$ are independent of the choice of basis~\cite{ref53}.
For a geodesic polygon the angle defect fixes this rotation up to orientation{~[Fig.~\ref{fig:geometry}(c,d)]}, giving the spinor matrix (see Sec.~S1 of the SM~\cite{ref55})
\begin{equation}
\begin{split}
W_p&=\exp(i\Delta\theta_{p,q}\frac{\sigma_z}{2}),\\
\Delta\theta_{p,q}&=(p-2)\pi-2\pi \frac{p}{q}.
\end{split}
\label{eq:holonomy}
\end{equation}
The two spin components see opposite fluxes $\Phi_\SC=\pm\Delta\theta_{p,q}/2$ through each plaquette.
Ordinary hopping has $\Phi=0$.
The two components acquire phases $\pm2\pi/3$ on $\{10,3\}${~[Fig.~\ref{fig:geometry}(c)]}.
On $\{12,3\}$ the tangent frame turns through $2\pi$, giving a relative minus sign for both spin components{~[Fig.~\ref{fig:geometry}(d)]}.
The spin connection is then gauge equivalent to a spin-independent $\pi$ flux, the Kasteleyn flux of Eq.~\eqref{eq:kasteleyn} for a twelve-sided plaquette.
Hopping along a bond and immediately back cancels the phase, so the local second moment of the hopping spectrum is $q_i t^2$ for a site with $q_i$ neighbors in either model.
Moving spectral weight towards or away from half filling is therefore possible even with this local measure of the kinetic energy fixed.

\textit{N\'{e}el order parameter.---}For $W_p\neq\pm1$, the spin connection reduces the spin-rotation symmetry from $\mathrm{SU}(2)$ to $\mathrm{U}(1)$, so the two components of the N\'eel vector transverse to $\sigma_z$ form an $XY$ doublet. For $W_p=\pm1$, a real gauge common to both spins restores $\mathrm{SU}(2)$. We take the staggered spin polarization along $\sigma_z$ as the N\'eel order parameter, since transverse polarization cannot lower the critical coupling (Sec.~S3 of the SM~\cite{ref55}). The corresponding uniform mass anticommutes with the hopping Hamiltonian and opens a full gap. With $\eta_i=+1$ ($-1$) on sublattice A (B) decoupling the Hubbard repulsion gives
\begin{equation}
m=\frac1N\sum_i\eta_i\langle n_{i\uparrow}-n_{i\downarrow}\rangle,
\qquad \Delta_U=\frac{Um}{2}.
\label{eq:order}
\end{equation}
Here $N$ is the number of sites, and $m=1$ for a fully polarized N\'{e}el configuration.
Figure~\ref{fig:order}(a,b) shows the branch with $m\geq0$ for a uniform staggered mass $\Delta_U$. To see how the hopping controls its onset, let $h_{0\sigma}$ be the one-particle hopping matrix for spin $\sigma=\pm1$ and $\Gamma_{ij}=\eta_i\delta_{ij}$. Since every hop connects opposite sublattices, $\{h_{0\sigma},\Gamma\}=0$. The N\'eel mass matrix $\Gamma\otimes\sigma_z$ therefore mixes each state at energy $\varepsilon_n$ with its partner at $-\varepsilon_n$. In each spin block this gives
\begin{equation}
h_{U\sigma}=h_{0\sigma}-\sigma\Delta_U\Gamma,
\qquad |E_n|=\sqrt{\varepsilon_n^2+\Delta_U^2}.
\label{eq:energies}
\end{equation}
At half filling the negative-energy state is occupied.
For $|\varepsilon_n|\gg\Delta_U$, the occupied level moves down by only $\Delta_U^2/(2|\varepsilon_n|)$ to leading order, {see Sec.~S2 in the SM~\cite{ref55}}. An occupied state drawn from a zero-energy pair can lower its energy by the full $\Delta_U$.
Upon summing over occupied states, the energy gained per site must overcome the mean-field cost $\Delta_U^2/U$ for a mass to form.
Thus the same on-site repulsion is most effective when hopping puts sufficient spectral weight close to half filling.

The bare staggered susceptibility quantifies this propensity toward nucleation.
A magnetic field $h$ conjugate to the staggered magnetization adds the term $-h\sum_i\eta_i(n_{i\uparrow}-n_{i\downarrow})$.
Let $m_0(h)$ be the resulting staggered magnetization of the noninteracting lattice.
From Eq.~\eqref{eq:energies} the bare susceptibility $\chi_\st^{0}=\left.\partial m_0/\partial h\right|_{h=0}$ and the instability criterion for the uniform N\'{e}el mass are~\cite{ref55}
\begin{equation}
\chi_\st^{0}(T)=\frac1N\sum_n\frac{\tanh(\frac{\beta|\varepsilon_n|}{2})}{|\varepsilon_n|}
\,\, {\rm and}\,\, \frac{U_{*}}{2}\chi_\st^0=1.
\label{eq:susceptibility}
\end{equation}
Here $\beta=1/(k_BT)$ is the inverse temperature. The energies are those of one normal spin block, since its time-reversed partner has the same spectrum.
We set Boltzmann's constant $k_B$ to one and take $T\to0^+$ after the weak-field limit.
The criterion follows because the polarization responds to the total field $h+Um/2$.
The uniform critical coupling $U_*=2/\chi_\st^{0}$ is thus inversely proportional to the bare susceptibility, and a switch at fixed $U$ occurs when $U$ lies between the critical couplings of the two hopping prescriptions.

On the $\{10,3\}$ lattice shown in Fig.~\ref{fig:order}(a), the spin connection gives rise to zero-energy states, such that an arbitrarily weak repulsive interaction can induce N\'eel order. By contrast, on the $\{12,3\}$ lattice [Fig.~\ref{fig:order}(b)], an arbitrarily weak repulsive interaction is insufficient to induce N\'eel order. Here the spin connection redistributes the low-energy states, weakening the staggered response and raising the repulsion needed for order. Thus, at $U=t$, the spin connection induces N\'eel order on $\{10,3\}$ and restores the unpolarized state on $\{12,3\}$. Both unpolarized states remain locally stable at $U=t$ when the spin polarization can vary from site to site. On an 80-site $\{10,3\}$ lattice, the spin connection also induces N\'eel order at $U=1.5t$, even though neither hopping spectrum has zero-energy levels (Secs.~S2 and S3 of the SM~\cite{ref55}).

\textit{Mean-field gap equation.---} Beyond the critical coupling, the order parameter must reproduce itself through the levels it polarizes.
At zero temperature this self-consistency condition is
\begin{equation}
m=\frac1N\sum_n\frac{\Delta_U}{\sqrt{\varepsilon_n^2+\Delta_U^2}},\quad m>0.
\label{eq:gap}
\end{equation}
On the $\{10,3\}$ lattice, the zero-energy states created by the spin connection seed N\'eel order. As the mass grows, states over a wider range of energies acquire a staggered spin polarization. At $U=t$, finite-energy states already carry most of the ordered moment (Sec. S2 of the SM~\cite{ref55}). Deeper in the ordered phase, the moments for ordinary and geometric hopping approach one another [Fig.~\ref{fig:order}(a,b)].

To relate the opposite responses to interference around a plaquette,
consider a planar bipartite lattice with $N_A=N_B$ and let $h_{AB}$ be the block of $h_{0\sigma}$ that connects the two sublattices, so that $|\det h_{0\sigma}|=|\det h_{AB}|^2$.
Expanding $\det h_{AB}$ over the $N_{\rm match}$ perfect dimer coverings gives $|\det h_{AB}|\leq N_{\rm match}t^{N/2}$. The bound is saturated when every plaquette carries Kasteleyn's flux~\cite{ref48,ref49,ref50}
\begin{equation}
\Phi_K=\pi\Big(\frac{p}{2}-1\Big),\qquad {\rm and} \qquad \Phi_{\rm SC}-\Phi_K=-\frac{\pi p}{q},
\label{eq:kasteleyn}
\end{equation}
both modulo $2\pi$.
Since $|\det h_{0\sigma}|=\prod_n|\varepsilon_n|$, the Kasteleyn flux maximizes the geometric mean of the absolute level energies.
If the lattice admits a perfect dimer covering, the product is then positive and there are no zero-energy levels.
Away from this flux the covering amplitudes can interfere destructively.
The staggered susceptibility weights each level by $1/|\varepsilon_n|$ at zero temperature, so its minimum cannot be inferred from the determinant alone. The flux that minimizes the energy of the half-filled band is a separate question~\cite{ref54,ref55}.

Equation~\eqref{eq:kasteleyn} fixes which hopping realizes $\Phi_K$. Ordinary hopping does so for $p\equiv2\pmod 4$, and geometric hopping does so when $p/q$ is an even integer.
In all seven tilings studied where only one prescription realizes $\Phi_K$, that prescription yields the larger $U_*$ (Fig.~\ref{fig:tilings}).
For ordinary hopping on these two tilings, the Kasteleyn flux determines the behavior of the DOS at zero energy. On $\{10,3\}$ the ordinary hopping realizes \(\Phi_{\rm K}=0\), and \(\rho(0)=0\). The spin connection moves the flux away from \(\Phi_{\rm K}\) to \(\Phi_{\rm sc}=\pm2\pi/3\), giving \(\rho_{\mathrm{SC}}(0)>0\). On $\{12,3\}$ the ordinary flux differs as \(\Phi_{\rm K}=\pi\), and \(\rho(0)>0\). The spin connection brings the flux to \(\pi\), and
\(\rho_{\mathrm{SC}}(0)=0\). The DOS curves in the SM~\cite{ref55} show both reversals.
For $W_p=+1$, as on $\{10,5\}$, $\{12,4\}$, and $\{8,8\}$, a choice of local frames makes every link ordinary, and the two responses coincide despite the curvature.
When both fluxes differ from $\Phi_K$, the effect of the connection can depend on the repulsion. On the $\{8,3\}$ lattice, for instance, the spin connection raises \(U_*\) to \(0.57t\), yet at \(U=t\) it increases \(m\) by an order of magnitude~\cite{ref55}.

\textit{Charge-density wave.---}The CDW and N\'{e}el mass terms differ only in the relative sign of the staggered potential on the two spin blocks.
A nearest-neighbor repulsion $V\sum_{\langle i,j\rangle}\,n_in_j$, with $n_i=n_{i\uparrow}+n_{i\downarrow}$ and each nearest-neighbor bond counted once, favors a transfer of charge between the sublattices, measured by the staggered density $\delta_i=\eta_i(\langle n_i\rangle-1)$ and its lattice average $\delta_{\CDW}=N^{-1}\sum_i\delta_i$.
The corresponding mass matrix $\Gamma\otimes\mathds{1}_2$ for a uniform staggered potential acts with the same sign on both spins, preserves time reversal, and anticommutes with the bipartite hopping.
For both ordinary and geometric hopping, the two spin blocks are decoupled and related by time reversal, so this sign drops out of the bare response, and the uniform CDW channel inherits the staggered susceptibility $\chi^{0}_{\st}$ of Eq.~\eqref{eq:susceptibility}~\cite{ref55}.
In the Hartree approximation, a uniform staggered density $\delta$ shifts the potential on site $i$ by $-\eta_iVq_i\delta$, where $q_i$ is the number of neighbors present at that site.
In contrast to the on-site $U$, the nearest-neighbor $V$ thus couples to the local coordination.
For equivalent sites with coordination $q$, the uniform charge instability occurs at
\begin{equation}
 qV_*\chi^{0}_{\st}=1,
 \label{eq:charge}
\end{equation}
the CDW counterpart of $U_*=2/\chi^{0}_{\st}$.
On the lattice with OBC, however, $q_i$ is not constant: a finite fraction of the sites lies on the boundary, where the coordination can be reduced, $q_i<q$ [Fig.~\ref{fig:geometry}(a,b)], see Sec.~S5 of the SM~\cite{ref55}. The staggered field is weaker near the edge, and
the Hartree potential \(V\sum_{\langle i,j\rangle}\langle n_j\rangle\) is spatially nonuniform already in
the symmetric phase. We therefore determine $V_*$ as the smallest repulsion at which the largest eigenvalue of the linearized Hartree equation, restricted to neutral staggered modes at fixed filling, reaches unity as $T\to0^+$~\cite{ref55}.
The same bonds enter both hopping
prescriptions. At intermediate repulsion the spin connection favors a CDW on $\{10,3\}$,
where it produces finite zero-energy DOS, and suppresses a CDW on $\{12,3\}$, where it removes this spectral weight [Fig.~\ref{fig:order}(c,d)].

\textit{Discussion and outlook.---}The spin connection preserves time reversal yet controls whether repulsion spontaneously breaks it through N\'eel ordering. Zero-energy states seed the moment on $\{10,3\}$, while on $\{12,3\}$ the redistribution of finite-energy levels alone suffices to suppress it. Thus the plaquette phase acts through the full low-energy staggered response, as given by Eq.~\eqref{eq:susceptibility} and Table~S3 of the SM~\cite{ref55}.

These Hartree results concern OBC lattices, in which most sites are undercoordinated. On the two unpolarized branches, the Néel moment would first nucleate in a profile that places $78\%$ and $81\%$ of its weight on such sites, which make up $71\%$ and $78\%$ of the respective lattices~\cite{ref55}. Localization of low-energy modes can also be controlled externally: on the same 2,880-site $\{10,3\}$ lattice, a non-Hermitian magnetic field can localize the left near-zero modes near the center and the right ones at the boundary~\cite{LeongRoyNHFields2026}.
On $\{12,3\}$, ordinary hopping is real and the geometric $\pi$ flux admits a real gauge common to both spins. Half-filled determinant quantum Monte Carlo is therefore free of the sign problem~\cite{ref58} and could test the suppression of N\'eel order.

Finally, electrical circuits with tunable complex hoppings already thread a uniform flux through the plaquettes of hyperbolic lattices~\cite{ref27}.
Two such circuits with conjugate phases emulate the two spin blocks of Eq.~\eqref{eq:hopping}, and their resonance spectra reveal the zero-energy levels and the level spacings that control $\chi^{0}_{\st}$.
For the interacting problem, ultracold-atom experiments offer a route to combining opposite Peierls phases for two internal states, as in the time-reversal-invariant Hofstadter model~\cite{ref59,ref60,ref61,ref62,ref63}, programmable optical-tweezer arrays with tunable connectivity and Hubbard repulsion~\cite{ref64}, and site-resolved detection of staggered spin order~\cite{ref65}.
Such a simulator could compare the two prescriptions at the same repulsion and hopping magnitude.
Turning on the link phases should produce a staggered spin imbalance on the $\{10,3\}$ lattice and extinguish it on the $\{12,3\}$ lattice.
Measuring the sublattice imbalance in the total density would separately probe the CDW order parameter.
Our results thus identify the plaquette holonomy as a geometric control parameter for interaction-driven mass generation on curved lattices.

\textit{Acknowledgment.---}We would like to thank Stefan \DJ{}or\dj{}evi\'{c} and Bitan Roy for fruitful discussions and useful comments.
A.\DJ{}. acknowledges the funding provided by the Faculty of Physics, University of Belgrade, through the grant number 451-03-33/2026-03/200162 by the Ministry of Science, Technological Development and Innovations of the Republic of Serbia. 
V.~J. acknowledges the support by Fondecyt (Chile) Grant No.~1230933. Both authors also acknowledge  the Science Fund of the Republic of Serbia, Serbian Scientific Cooperation Program with the Diaspora: Support for Visits of Diaspora Scientists, under Project TopArtGravity No. 220. 
OpenAI ChatGPT and Anthropic Claude assisted with manuscript editing, figure preparation, and supplementary numerical checks.

\bibliography{reference}

 \end{document}